\documentclass[aps,prl,twocolumn,superscriptaddress,longbibliography]{revtex4-2}
\usepackage[T1]{fontenc}
\usepackage{amsmath,amssymb,amsthm,bm,graphicx,braket,booktabs}
\usepackage{placeins}
\usepackage[colorlinks=true,linkcolor=blue,citecolor=blue,urlcolor=blue]{hyperref}
\newcommand{\Tr}{\operatorname{Tr}}
\newtheorem{theorem}{Theorem}
\begin{document}
\title{Symmetry spectroscopy from dynamical entanglement-spectrum crossings}
\author{Yu-Qin Chen}
\email{yqchen@gscaep.ac.cn}
\affiliation{Graduate School of China Academy of Engineering Physics, Beijing 100193, China}
\author{Xiaoting Wang}
\email{xiaoting@uestc.edu.cn}
\affiliation{Institute of Fundamental and Frontier Sciences, University of Electronic Science and Technology of China, Chengdu, Sichuan, 610051, China}
\begin{abstract}
Detecting that a conservation law is broken does not by itself identify the processes responsible. We show that the gap opened at an entanglement-spectrum crossing constrains how many charge transfers, each changing the total charge, these processes require. Under charge-conserving evolution, branches from different subsystem charge sectors can cross. At an isolated transverse crossing, we prove that a weak perturbation can open a gap only at order $n$ or higher in its strength, where $n$ is the minimum number of charge transfers linking the two sectors. An asymptotic gap exponent $r$ therefore rules out any mechanism requiring more than $r$ transfers as the sole source of the gap. On a U(1) quantum link ladder, three routes to the same charge difference require 2, 4, and 6 transfers and give gap exponents near these values. The two longer routes combine perturbations that individually leave the crossing intact but together open a gap. If no sequence of transfers links the sectors, a residual symmetry protects the crossing. In a model of water vibrations, unit changes in the polyad number open gaps, whereas changes in multiples of three leave the same crossings protected. Gap exponents at entanglement-spectrum crossings can thus rule out symmetry-breaking mechanisms even when they produce the same charge change.
\end{abstract}
\maketitle

\textit{Introduction.---}A conserved charge restricts which processes can connect many-body states. When a pure state evolves in a fixed sector of an additive charge, the reduced density matrix separates into blocks labeled by subsystem charge~\cite{GoldsteinSela2018}. Its eigenvalues, the Schmidt weights, form the entanglement spectrum (ES)~\cite{LiHaldane2008}. Branches from different blocks can cross as the state evolves. If a weak perturbation opens a gap at such a crossing, what does the scaling of that gap reveal about the processes that mix the two branches?

Measurements of conserved quantities can detect symmetry-breaking errors in quantum simulators~\cite{BonetMonroig2018,McArdle2019}. Such a signal does not by itself identify the processes responsible. Symmetry-resolved entanglement gives the entropy contribution of each subsystem charge sector~\cite{GoldsteinSela2018,Xavier2018}, and entanglement asymmetry quantifies symmetry breaking in the reduced state~\cite{Ares2023}. In gapped ground states, the hierarchy of Schmidt weights reflects perturbative processes near the cut~\cite{Alba2012}. In the Bose--Hubbard Mott phase, these processes transfer bosons across the cut~\cite{Alba2013}. After a quench, Schmidt weight can move across logarithmic rank scales in a spin chain~\cite{ZhangLiuChen2026Scales}, and charge diffusion broadens its distribution across those scales in charge-conserving random circuits~\cite{ZhangLiuChen2026Embezzlement}. During a quench, individual ES branches can cross~\cite{Torlai2014,GongUeda2018} or undergo avoided crossings near entanglement-driven dynamical quantum phase transitions~\cite{DeNicola2021}. Varying the band dispersion in a free-fermion quench can open a gap in the single-particle entanglement spectrum~\cite{LuYu2019}. In driven Ising chains, the leading Schmidt weights can cross in different subsystem parity sectors~\cite{GadgePremJha2026}. Breaking parity in the initial state can open a gap at these crossings under parity-conserving evolution~\cite{WangZhangYinJiang2026}.

\begin{figure*}[t]
 \centering
 \includegraphics[width=0.98\textwidth]{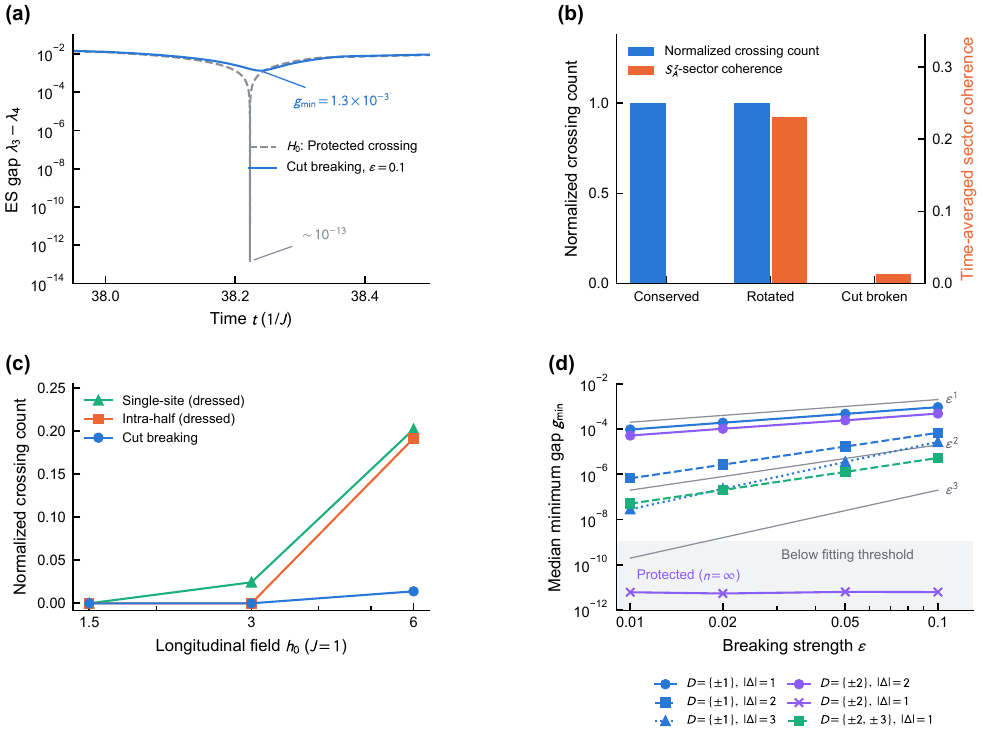}
 \caption{\label{fig:xxz}XXZ crossing response at $L=10$. (a) Gap $\lambda_3-\lambda_4$ versus time (semilogarithmic), with a numerical residual $\sim10^{-13}$ under $H_0$ and a minimum of $1.3\times10^{-3}$ under $H_0+0.1V_1$. (b) Normalized crossing count (left) and time-averaged $S_A^z$-sector coherence (off-block Frobenius norm, right) for the unperturbed, jointly rotated, and $V_1$-broken systems ($\epsilon=0.1$ for $V_1$). Both axes are linear. (c) Normalized count versus $h_0$ (log field, linear count) at fixed disorder and $\epsilon=0.1$. Within-half terms use dressed states and $V_1$ uses the bare product. In (b,c) exchanges with refined gaps below $10^{-6}$ are counted and normalized to 287 unperturbed crossings. (d) Median minimum gaps versus $\epsilon$ (log--log). The total magnetization transfers $D$ for $V_1,V_2,V_{23}$ are $\{\pm1\},\{\pm2\},\{\pm2,\pm3\}$, respectively. $|\Delta|$ is the absolute subsystem magnetization difference. Gray guides mark powers one through three. The parity control lies below the $10^{-9}$ fitting threshold (shaded). The plotting floor is $10^{-12}$. Panels (b)--(d) pool two preparations for each of four disorder realizations.}
\end{figure*}

In the gap-scaling scans, we hold the definite-charge initial state and the bipartition fixed and vary the strength of a perturbation in the Hamiltonian to isolate the effect of symmetry breaking during evolution. We start from an isolated transverse crossing of two positive Schmidt weights in different charge sectors. At each strength, we track the local minimum gap of the same pair as the crossing shifts in time.

For such a crossing in finite dimension, the minimum number of allowed total-charge transfers whose sum equals the subsystem charge difference sets the lowest possible gap-opening order. The gap opens at that order when the corresponding effective coupling is nonzero. If no sequence of transfers connects the sectors, a residual symmetry keeps the branches from mixing. For several commuting charges, the transfers must add up to the required change in every component. Distinct perturbations may then have to act together to open a gap. For weak breaking on one side of the cut and a dressed local preparation, the induced charge-changing coupling across the cut scales inversely with the nonresonant local level separation.

In the disordered XXZ chain, different breaking terms produce distinct gap-opening orders or preserve a crossing by parity. Quantum simulators realize lattice gauge dynamics~\cite{Martinez2016,Yang2020gauge}. In a U(1) quantum link ladder, terms that individually preserve the cut-charge blocks can act together to open a gap. Three routes to the same double-dipole charge difference require at least two, four, and six transfers, respectively. A quadratic minimum gap in the weak-breaking limit rules out either longer route as the sole source of the gap. Quantum simulations also address molecular vibrational dynamics~\cite{Sparrow2018,Malpathak2024} and vibronic spectra~\cite{Wang2020vibronic}. Vibrational couplings entangle molecular modes~\cite{Hou2006,Hou2009,ZhaiZheng2015,PerezArce2018,Glaser2024}, and near-resonant couplings group states into polyads labeled by an approximately conserved combination of mode occupations~\cite{KrasnoshchekovStepanov2013}. In a model of water vibrations, unit changes in the polyad quantum number produce second- and fourth-order gaps, whereas changes restricted to multiples of three keep the same branches in distinct sectors. In a two-mode Fermi model, single-mode and intermode breaking give different median gaps at weak breaking and equal maximum polyad variance.

\textit{Theory.---}Consider first the unperturbed evolution ($\epsilon=0$). A fixed local change of basis can make the conserved charge explicit. Let $W=W_A\otimes W_B$ be a product unitary such that $W^\dagger H_{\rm s}W$ conserves $Q=Q_A+Q_B$ and the pure state $W^\dagger\ket{\psi_0}$ has total charge $Q_0$. In this basis, each charge $q$ on $A$ is paired with charge $Q_0-q$ on $B$. Orthogonality of the $B$ sectors gives the reduced state $\rho_A(t,0)=\Tr_B\ket{\psi(t,0)}\bra{\psi(t,0)}$ the block form
\begin{equation}
 W_A^\dagger\rho_A(t,0)W_A=\bigoplus_q\rho_A^{(q)}(t).
 \label{eq:blocks}
\end{equation}
The charge sectors are fixed in time. Eigenvalue branches from distinct sectors can cross without hybridizing~\cite{Chang2019}. At a crossing of positive Schmidt weights $\lambda_k$, the entanglement energies $-\log\lambda_k$ give the same gap exponent.

Since $W_A$ preserves the Schmidt weights at every time, we work in the charge frame. We evolve a fixed pure state of definite total charge under the finite-dimensional Hamiltonian $H(\epsilon)=H_{\rm s}+\epsilon V$, with $[H_{\rm s},Q]=0$. In units where charge differences are integers, decompose $V=\sum_\delta V_\delta$ by the charge transfer $\delta$, with $[Q,V_\delta]=\delta V_\delta$. The set $D=\{\delta\ne0:V_\delta\ne0\}$ collects the nonzero transfers, and Hermiticity gives $V_{-\delta}=V_\delta^\dagger$, so $D=-D$. The minimum number of transfers that sum to a charge difference $\Delta$ is
\begin{equation}
 n(\Delta)=\min\left\{k\ge0:\Delta=\sum_{j=1}^k\delta_j,\ \delta_j\in D\right\},
 \label{eq:steps}
\end{equation}
where the empty sum gives $n(0)=0$ and $n=\infty$ if no representation exists. The same definition applies to vectors of commuting charges. Consider two branches from distinct sectors $q,q'$ that meet at $(t_0,\lambda_*)$, with $\lambda_*>0$ and $\Delta=q'-q$. Assume the doublet is isolated from the remaining spectrum, each branch is simple within its block, and $\partial_t(\lambda_q-\lambda_{q'})|_{t_0}\ne0$. A perturbation can both shift the crossing time and mix the branches. The gap at the original time $t_0$ includes the resulting detuning. We therefore track $g_{\min}(\epsilon)$, the minimum separation of the pair over a fixed small interval about $t_0$. For finite $n$, the opening order $r$, when it exists, satisfies
\begin{equation}
 r\ge n,\qquad
 g_{\min}(\epsilon)=2|\kappa_r|\,|\epsilon|^r+o(|\epsilon|^r).
 \label{eq:response}
\end{equation}
Here $\kappa_r$ is the first nonzero coefficient of the off-diagonal coupling in a two-level matrix with the same eigenvalues as the doublet, evaluated along the trajectory where its diagonal entries coincide. If $\kappa_n$ vanishes, the gap opens at the next nonzero order or the crossing remains exact.

Each insertion of $V$ in the Dyson expansion supplies at most one nonzero transfer. For a ket of order $a$ and a bra of order $b$, the partial trace pairs equal $B$ charges, so the surviving $A$ charges differ by a sum of at most $a+b$ transfers. The charge neutrality of the unperturbed resolvents carries this counting through the spectral projection onto the doublet~\cite{Bravyi2011,SM}. The off-diagonal coupling is therefore $O(|\epsilon|^n)$ and includes virtual processes and their interference. At zero diagonal detuning, twice its magnitude gives the leading term of the minimum gap in Eq.~\eqref{eq:response}. In a two-spin example with $n=1$, different perturbations give a linear gap, a quadratic gap, or an exact crossing~\cite{SM}.

When $n(\Delta)=\infty$, the difference $\Delta$ lies outside $\operatorname{span}_{\mathbb Z}D$. A residual product symmetry of $H(\epsilon)$ then protects the ES crossing~\cite{GongUeda2018,SM}. For a preparation that varies smoothly within one residual sector, the branches occupy distinct subsystem sectors and their transverse crossing persists at small $\epsilon$. For scalar integer charge, the conserved label is $Q\bmod\gcd D$ when $D$ is nonempty and $Q$ itself when $D=\varnothing$.

For a perturbation confined to $A$, we now prepare $A$ in an eigenstate of its perturbed local Hamiltonian $H_A+\epsilon V_A$. Write $H_{\rm s}=H_A+H_B+H_{AB}$ with charge-conserving local parts, and let $Y_A(\epsilon)=1+\epsilon K_A+O(\epsilon^2)$ diagonalize $H_A+\epsilon V_A$ in the unperturbed eigenbasis. In this frame the dressed preparation $Y_A(\epsilon)\ket{\phi_A}\otimes\ket{\phi_B}$ returns to the reference product of definite charge, and the coupling across the cut acquires the term $\epsilon[H_{AB},K_A]$~\cite{SM}. Its charge-changing part has the characteristic energy scale
\begin{equation}
 |\epsilon|\,\|V_A\|\,\|H_{AB}\|/\delta E_A,
 \label{eq:local}
\end{equation}
for a nonresonant local level separation $\delta E_A$ and $|\epsilon|\|V_A\|/\delta E_A\ll1$. For this dressed preparation, a linear gap between branches separated by charge $\Delta$ requires a component of $[H_{AB},K_A]$ with transfer $\Delta$ or $-\Delta$. The same estimate holds for a perturbation on $B$~\cite{SM}.

\textit{Disordered XXZ chain.---}We use an open spin-$1/2$ chain with $H_0=\sum_j J(S_j^xS_{j+1}^x+S_j^yS_{j+1}^y+\Delta_zS_j^zS_{j+1}^z)+\sum_jh_jS_j^z$, $J=1$, $\Delta_z=0.6$, and $h_j=h_0+r_j$, where $r_j\sim\mathcal U[-1,1]$. The left half $A$ ends at site $c$. At the reference field $h_0=3$, we start from products of half-chain eigenstates with zero total magnetization ($Q=\sum_j S_j^z$). The cut term $V_1=S_c^xS_{c+1}^z+S_c^zS_{c+1}^x$ changes $Q$ by $\pm1$ and opens a gap between the third and fourth Schmidt weights [Fig.~\ref{fig:xxz}(a)]. Rotating $H_0$ and the preparation by the same product unitary $R$ preserves the entire ES trajectory, with conserved charge $RQR^\dagger$. A local rotation thus changes the coherence between the original $S_A^z$ sectors but leaves every crossing intact [Fig.~\ref{fig:xxz}(b)].

\begin{figure}[t]
 \centering
 \includegraphics[width=0.89\columnwidth]{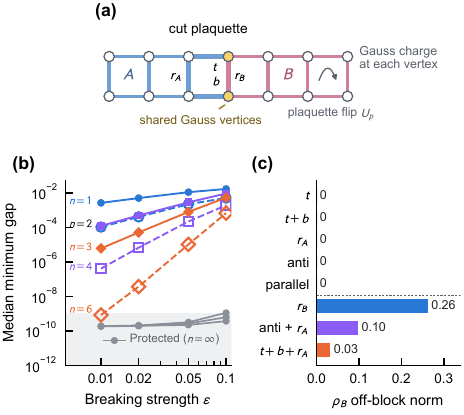}
 \caption{\label{fig:gauge}Cooperative gauge breaking on the $L_x=6$ ladder. (a) On the highlighted plaquette, $t,b,r_A$ (blue) belong to $A$ and $r_B$ (pink) to $B$. Yellow vertices are shared. (b) Median minimum gap versus $\epsilon$ (log--log) for $\Delta=\pm d_B$ (dipole, solid) and $\pm2d_B$ (double dipole, dashed). Blue circles, purple squares, and orange diamonds denote $r_B$, anti+$r_A$, and $t+b+r_A$. Labels give the lowest allowed order $n$. The black $n=2$ marks both the $r_B$ double dipole and the anti+$r_A$ dipole. For the double dipole, event-wise fits over the three smallest strengths give median exponents (interquartile ranges) of $1.89$ ($1.68$--$1.99$), $3.96$ ($3.75$--$4.10$), and $5.86$ ($5.44$--$6.47$), from 449, 439, and 401 of the 450 reference crossings, respectively. These 450 crossings occur in two of the four disorder realizations. Gray curves show protected cases ($t+b$, $r_A$, anti). Shading marks $g_{\min}<10^{-9}$. (c) Off-block Frobenius norm $C_B$ of $\rho_B$ at $\epsilon=0.05$ (linear axis), maximized over sampled times and preparations. The two shared-vertex charges $G_v^B$ label the blocks. Panels (b,c) use two initial states for each disorder realization.}
\end{figure}

For dressed preparations, raising $h_0$ from 3 to 6 at fixed disorder lowers the median avoided-crossing gap from $1.1\times10^{-4}$ to $3.1\times10^{-5}$ under on-site transverse fields and from $1.9\times10^{-4}$ to $6.1\times10^{-5}$ under symmetry-breaking bonds within each half. For $V_1$, which acts across the cut on the bare product, the median rises from $1.3\times10^{-4}$ to $1.9\times10^{-4}$. The medians are taken over different sets of events at each field~\cite{SM}. The decrease for both within-half terms is consistent with Eq.~\eqref{eq:local}, whose energy denominators grow with $h_0$. More of their crossings then stay below the gap threshold [Fig.~\ref{fig:xxz}(c)].

We next use the bare preparation at $h_0=3$. The term $V_1$ transfers one magnetization unit, $V_2$ transfers two, and $V_{23}=V_2+V_3$ allows two or three, with either sign~\cite{SM}. At $|\Delta|=1$, $V_1$ opens a linear gap, $V_2$ preserves the crossing by parity, and $V_{23}$ opens a quadratic gap through $3-2=1$ [Fig.~\ref{fig:xxz}(d)]. For $|\Delta|=2$, $V_2$ opens a linear gap. With $V_1$ alone, separations of two and three units give nearly quadratic and cubic gaps, from 65 and 5 crossings, respectively [Fig.~\ref{fig:xxz}(d), Table~\ref{tab:xxz}]. The same exponent trends persist at $L=12,14$, with four crossings at $|\Delta|=3$ for each size [Fig.~\ref{fig:xxz_checks}(b)].

\textit{Gauge theory.---}On a U(1) quantum link ladder~\cite{ChandrasekharanWiese1997}, different perturbations can produce the same change in Gauss charge at the cut. With spin-1 link operators $E_\ell=S_\ell^z$ and $U_\ell=S_\ell^+$, the Hamiltonian is $H_0=-J\sum_p(U_p+U_p^\dagger)+\sum_\ell(h_\ell E_\ell+g_\ell E_\ell^2)$, where $U_p$ is the oriented plaquette product, $J=1$, $h_\ell\in[-0.6,0.6]$, and $g_\ell\in[0,0.5]$. We start from states with definite Gauss charges $G_v$. At the two yellow vertices in Fig.~\ref{fig:gauge}(a), links from both subsystems contribute to $G_v=G_v^A+G_v^B$. The pair of charges $G_v^B$ at these vertices labels the charge blocks of $\rho_B=\Tr_A\ket{\psi}\bra{\psi}$ in the unperturbed evolution.

Raising the flux on $t,b,r_A$, or $r_B$ by one unit changes the four vertex charges of the cut plaquette by $d_t,d_b,d_A$, or $d_B$, respectively. A single-link term $S_\ell^x$ can raise or lower that flux. The antiparallel term (anti), $(S_t^+S_b^-+\mathrm{h.c.})/2$, produces the charge change $\pm d_{\rm anti}=\pm(d_t-d_b)$ in one transfer. The separate link terms $t+b$ require two transfers to produce the same charge change. In either case one further transfer on $r_A$ cancels the charge changes at the left vertices, leaving the dipole on the right,
\begin{equation}
 d_B=d_{\rm anti}+d_A=d_t-d_b+d_A.
 \label{eq:cooperative}
\end{equation}
The shortest routes to $d_B$ thus require one transfer for $r_B$, two for anti+$r_A$, and three for $t+b+r_A$. For the double dipole $2d_B$, the minimum counts double to two, four, and six. On the six-plaquette ladder, the fitted gap exponents lie close to these three opening orders [Fig.~\ref{fig:gauge}(b), Table~\ref{tab:gauge}].

The antiparallel term and $r_A$ each preserve the cut-charge blocks. Applied together, they produce coherence between the blocks [Fig.~\ref{fig:gauge}(c)]. The terms $t$, $t+b$, and the parallel term $(S_t^+S_b^++\mathrm{h.c.})/2$ also preserve the blocks when applied separately. Table~\ref{tab:residual} gives the residual Gauss charges that protect them~\cite{SM}.

On a single plaquette, the right-rung fluxes $+1$ and $-1$ give a double-dipole crossing. At its unperturbed time $t_0$, all three routes give nearly quadratic gaps. The detuning caused by the shift in crossing time masks the higher-order mixing on the two longer routes. Following the local minimum of the same two branches gives nearly quadratic scaling for $r_B$, quartic for anti+$r_A$, and sixth-order for $t+b+r_A$~\cite{SM}.

\begin{figure}[t]
 \centering
 \includegraphics[width=0.98\columnwidth]{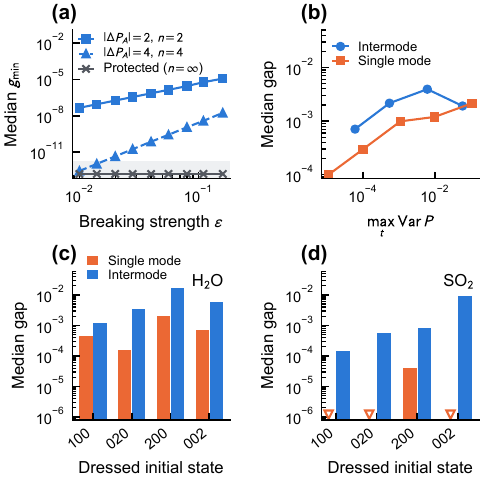}
 \caption{\label{fig:molecules}Transfer counting and mode support in molecular vibrations. (a) Median minimum gap on the H$_2$O $\nu_1$ cut versus breaking strength (log--log). Unit transfers give lowest allowed orders $n=2,4$. Gray crosses show the protected $3\mathbb Z$ control, whose medians lie below the numerical floor of $1.53\times10^{-13}$ at all nine strengths and are plotted at that floor. Shading marks gaps below the fitting threshold of ten times this floor. (b) Two-mode Fermi model from bare $\ket{3,0}$. Each point gives the median gap over resolved avoided crossings at one perturbation strength versus $\max_t\operatorname{Var}P$ (log--log). The set of resolved crossings changes with strength~\cite{SM}. (c,d) Median gaps at full breaking strength in H$_2$O and SO$_2$ (logarithmic vertical axes), pooled over resolved avoided crossings on the three single-mode cuts. Each pair of evolutions uses the same dressed preparation. Open triangles at the bottom mark cases with no resolved avoided crossing. Gaps already present under $H_P$ alone are listed in Table~\ref{tab:molecular}.}
\end{figure}

\textit{Molecular vibrations.---}In water, the allowed changes in the polyad quantum number $P=2n_1+n_2+2n_3$ determine which ES branches can mix. We obtain the three-mode Hamiltonians for H$_2$O and SO$_2$ from sextic CCSD(T) force fields in rectilinear normal coordinates~\cite{PySCF2020,Watson1968,SM}. For H$_2$O, we fix an initial state of definite $P$ in each scan and vary the strength of terms that change $P$ by one unit. Branches separated by two or four units of subsystem polyad require at least two or four such transfers, respectively. On the $\nu_1$ cut, fits to the minimum gap at individual crossings give median exponents of 1.99 and 4.00 [Fig.~\ref{fig:molecules}(a)]. Restricting the transfers to multiples of three conserves $P\bmod 3$ and leaves the same branch pairs in distinct blocks. Mixing the branches in either group requires a transfer outside $3\mathbb Z$.

In the two-mode Fermi model ($P=2n_1+n_2$), single-mode and intermode breaking from $\ket{3,0}$ have the same minimum transfer count at each reference crossing [Eq.~\eqref{eq:steps}]~\cite{SM}. At weak breaking and equal $\max_t\operatorname{Var}P$, intermode breaking gives the larger median gap [Fig.~\ref{fig:molecules}(b)]. At one matched variance, the medians over all 15 reference crossings differ by a factor of $3.1$~\cite{SM}.

At full strength in H$_2$O and SO$_2$, we evolve each dressed product under the same polyad-conserving $H_P$ with either single-mode or intermode breaking [Fig.~\ref{fig:molecules}(c,d)]. Each factor is an eigenstate of its single-mode Hamiltonian including the breaking terms, so the preparation absorbs single-mode breaking but not intermode breaking. Intermode breaking gives the larger median gap in all five preparations with resolved avoided crossings under both perturbations, and much larger intersector coherence in the dressed basis (Table~\ref{tab:molecular}). For H$_2$O $\ket{200}$ and $\ket{002}$, the same preparations already give median gaps under $H_P$ alone that are comparable to and larger than the intermode values, respectively. The ordering depends on the preparation: for bare $\ket{200}$ in H$_2$O, single-mode breaking gives the larger median gap~\cite{SM}.

\FloatBarrier
\textit{Conclusions and discussion.---}An asymptotic minimum-gap exponent $r$ rules out any mechanism that requires more than $r$ charge transfers as the sole source of the gap. On the gauge ladder, three routes to the same double dipole give exponents near two, four, and six. A residual charge can preserve a transverse crossing under weak breaking, as $P\bmod 3$ does in water.

At a fixed cut and preparation, tomography could track the moving gap as the perturbation strength varies~\cite{Smolin2012}. In our single-cavity simulations at one calibrated time, resolving a gap $g$ takes about $90/g^2$ shots~\cite{SM}. Sector-resolved measurements test a candidate charge. Gap exponents and protected crossings at a single cut thus test proposed breaking mechanisms and residual conservation laws.

\textit{Acknowledgement.---} GPT-6 assisted with parts of the code development and analytical derivations. All results were verified by the authors. This work was supported by the National Natural Science Foundation of China (No.~12504599, 12674603, 92265208), the Quantum Science and Technology-National Science and Technology Major Project (No.~2025ZD0300802), the Science Challenge Project (No.~TZ2025017), and the Sichuan Science and Technology Program (No.~2025YFHZ0336).

\bibliography{dynamical_entanglement_spectrum_refs}
\clearpage
\onecolumngrid
\begin{center}\textbf{\large Supplemental Material: Symmetry spectroscopy from dynamical entanglement-spectrum crossings}\end{center}
\medskip
\setcounter{equation}{0}
\setcounter{figure}{0}
\setcounter{table}{0}
\setcounter{section}{0}
\setcounter{subsection}{0}
\renewcommand{\theequation}{S\arabic{equation}}
\renewcommand{\thefigure}{S\arabic{figure}}
\renewcommand{\thetable}{S\arabic{table}}
\renewcommand{\thesection}{\Roman{section}}
\renewcommand{\theHequation}{S\arabic{equation}}
\renewcommand{\theHfigure}{S\arabic{figure}}
\renewcommand{\theHtable}{S\arabic{table}}
\renewcommand{\theHsection}{S\arabic{section}}
\renewcommand{\theHsubsection}{S\arabic{section}.\arabic{subsection}}

\section{Fixed blocks and the conditional gap-order theorem}
Choose a fixed product frame $W_A\otimes W_B$ in which $H_{\rm s}$ conserves the additive charge $\bm Q$ and the initial state has charge $\bm Q_0$. Evolution under $H_{\rm s}$ then gives $\ket{\psi(t,0)}=\sum_{\bm q}\ket{\phi_{\bm q}(t)}$, with $\ket{\phi_{\bm q}}\in\mathcal H_A^{(\bm q)}\otimes\mathcal H_B^{(\bm Q_0-\bm q)}$. Partial tracing eliminates cross terms with different $\bm q$, giving the fixed block structure~\cite{Chang2019}. Returning to the laboratory frame conjugates the reduced state by $W_A$, preserving its eigenvalues.

\begin{theorem}\label{thm:gap}
Let $H(\epsilon)=H_{\rm s}+\epsilon V$ be finite-dimensional and Hermitian. Mutually commuting additive charges $\bm Q=\bm Q_A+\bm Q_B$ are conserved by $H_{\rm s}$, and the pure initial state is independent of $\epsilon$ with definite $\bm Q_0$. Charge differences are integer vectors in fixed units. At $(t_0,0)$, two reduced-state branches from distinct local charges $\bm q,\bm q'$ meet at $\lambda_*>0$. The doublet is isolated from the remaining spectrum, each branch is simple in its block, and their difference has nonzero time derivative. Let $D$ be the set of nonzero charge transfers of $V$. Hermiticity gives $D=-D$, and $V$ may also have a neutral component. For $\bm\Delta=\bm q'-\bm q$, write $n=n(\bm\Delta)$ as in Eq.~\eqref{eq:steps}. Let $\lambda_+\ge\lambda_-$ denote the eigenvalues of the perturbed doublet. For a sufficiently small fixed $\eta>0$, define
\begin{equation}
g_{\min}(\epsilon)=\min_{|t-t_0|\le\eta}[\lambda_+(t,\epsilon)-\lambda_-(t,\epsilon)].
\label{eq:sm_gapdef}
\end{equation}
For finite $n$, $g_{\min}=O(|\epsilon|^n)$. Let $\kappa_j$ be the coefficient of $\epsilon^j$ in the off-diagonal element of the effective doublet matrix constructed below, evaluated along the trajectory where its diagonal entries coincide. If $\kappa_r$ is the first nonzero coefficient, then
\begin{equation}
r\ge n,\qquad g_{\min}(\epsilon)=2|\kappa_r||\epsilon|^r+o(|\epsilon|^r),\qquad \kappa_r\ne0.
\label{eq:sm_law}
\end{equation}
Thus $\kappa_n\ne0$ implies $r=n$. If $\bm\Delta$ is outside the integer lattice generated by $D$, residual symmetry preserves the local crossing exactly for sufficiently small $\epsilon$.
\end{theorem}
The fixed-charge scans in the spin, quantum-link, and truncated molecular models test these opening orders.

\subsection{Charge grading of real-time evolution}
Remove any fixed local dressing and decompose
\begin{equation}
V=V_{\bm0}+\sum_{\bm\delta\in D}V_{\bm\delta},\qquad
[Q_j,V_{\bm\delta}]=\delta_jV_{\bm\delta},\qquad V_{-\bm\delta}=V_{\bm\delta}^\dagger.
\end{equation}
The finite-dimensional Dyson expansion converges uniformly on bounded time intervals:
\begin{align}
\ket{\psi(t,\epsilon)}&=\sum_{a=0}^{\infty}\epsilon^a\ket{\psi^{(a)}(t)},\\
\ket{\psi^{(a)}(t)}&=(-i)^a\int_{0<s_a<\cdots<s_1<t}d^as\,
e^{-iH_{\rm s}(t-s_1)}V e^{-iH_{\rm s}(s_1-s_2)}
\cdots V e^{-iH_{\rm s}s_a}\ket{\psi_0},\qquad a\ge1.
\end{align}
For $t\ge0$, $\|\psi^{(a)}\|\le t^a\|V\|^a/a!$. Choosing one component $V_{\bm\delta_j}$ at each insertion gives an integrated state in the sector $\bm Q_0+\sum_{j=1}^a\bm\delta_j$. Its net transfer $\bm s_a$ is a sum of at most $a$ nonzero transfers.

\subsection{Partial tracing and forbidden orders}
The reduced-state expansion is
\begin{equation}
\rho_A=\sum_{k\ge0}\epsilon^k\rho_A^{(k)},\qquad
\rho_A^{(k)}=\sum_{a+b=k}\Tr_B\ket{\psi^{(a)}}\bra{\psi^{(b)}}.
\end{equation}
Additivity implies, for any operator $X$,
\begin{equation}
[Q_{A,j},\Tr_BX]=\Tr_B[Q_j,X],\qquad \Tr_B[Q_{B,j},X]=0.
\end{equation}
Thus an outer product with total transfer $\bm s_a-\bm s_b$ retains that transfer under partial tracing. Equivalently, the paired $B$ states must have equal charge. The surviving difference contains at most $a+b=k$ transfers. With local projectors $\Pi_{\bm q}$,
\begin{equation}
\Pi_{\bm q}\rho_A^{(k)}\Pi_{\bm q'}=0
\quad\text{for}\quad k<n(\bm q'-\bm q).
\label{eq:sm_forbidden}
\end{equation}
Other quantum numbers, finite support, or interference can raise the actual order above $n$.

Let $\mathcal F_k$ be the span of operator components whose transfers have word length at most $k$. Then
\begin{equation}
\mathcal F_j\mathcal F_k\subseteq\mathcal F_{j+k},\qquad
\mathcal F_j\subseteq\mathcal F_{j+1},\qquad \mathcal F_j^\dagger=\mathcal F_j.
\label{eq:sm_filter}
\end{equation}
Products add transfers through actual intermediate blocks. Equation~\eqref{eq:sm_forbidden} says $\rho_A^{(k)}\in\mathcal F_k$.

\subsection{An exactly isospectral effective doublet}
Isolation permits one contour $\Gamma$ enclosing the doublet near $t_0$. Choose real-analytic normalized unperturbed branch vectors $u_{\bm q}(t),u_{\bm q'}(t)$ within their fixed blocks. Define
\begin{equation}
P_\epsilon=\frac{1}{2\pi i}\oint_\Gamma(z-\rho_A)^{-1}dz,\qquad
P_0=\sum_{\bm a=\bm q,\bm q'}\ket{u_{\bm a}}\bra{u_{\bm a}}.
\end{equation}
The unperturbed resolvent $R_0=(z-\rho_A(t,0))^{-1}$ is charge neutral. With $\delta\rho=\rho_A(t,\epsilon)-\rho_A(t,0)$, the convergent Neumann series
\begin{equation}
(z-\rho_A)^{-1}=R_0+R_0\delta\rho R_0+
R_0\delta\rho R_0\delta\rho R_0+\cdots
\end{equation}
therefore keeps the order-$k$ coefficient of $P_\epsilon$ in $\mathcal F_k$.

Use the analytic direct rotation~\cite{Bravyi2011}
\begin{equation}
U_\epsilon=[P_\epsilon P_0+(1-P_\epsilon)(1-P_0)]
[1-(P_\epsilon-P_0)^2]^{-1/2}.
\end{equation}
For $\|P_\epsilon-P_0\|<1$, the inverse square root uses the branch near the identity. If the first bracket is $A_\epsilon$, then $A_\epsilon^\dagger A_\epsilon=1-(P_\epsilon-P_0)^2$ and $P_\epsilon A_\epsilon=A_\epsilon P_0$. The square-root factor commutes with $P_0$; consequently $U_\epsilon$ is unitary and maps $P_0$ to $P_\epsilon$. The binomial expansion preserves the same grading.

In the selected branch basis,
\begin{equation}
K(t,\epsilon)=\left.P_0U_\epsilon^\dagger\rho_AU_\epsilon P_0
\right|_{\operatorname{Ran}P_0}
=\begin{pmatrix}a&b\\b^*&d\end{pmatrix}
\end{equation}
is real analytic and exactly isospectral to the doublet. For finite $n$, the coefficients of $b$ below order $n$ vanish throughout a neighborhood of $t_0$, giving
\begin{equation}
b(t,\epsilon)=O(|\epsilon|^n),\qquad
\partial_tb(t,\epsilon)=O(|\epsilon|^n).
\label{eq:sm_b}
\end{equation}
For $n=\infty$, every Taylor coefficient vanishes and $b\equiv0$.

At $t_0$, put $\bar P=1-P_0$ and $R=\bar P(\lambda_*-\rho_A^{(0)})^{-1}\bar P$, with the inverse restricted to the complement. The first two coefficients are
\begin{align}
K^{(1)}&=P_0\rho_A^{(1)}P_0,\\
K^{(2)}&=P_0\rho_A^{(2)}P_0+P_0\rho_A^{(1)}R\rho_A^{(1)}P_0.
\end{align}
The second term in $K^{(2)}$ sums over the complementary spectral states at fixed $t_0$. Following the time of zero diagonal detuning adds the derivative term in Eq.~\eqref{eq:sm_moving_coefficient}.

\subsection{Moving crossing and the true minimum}
Let $h=a-d$. The doublet gap obeys
\begin{equation}
g(t,\epsilon)^2=h(t,\epsilon)^2+4|b(t,\epsilon)|^2,\qquad
v=\partial_th(t_0,0)\ne0.
\label{eq:sm_g2}
\end{equation}
The implicit function theorem gives a real-analytic $t_c(\epsilon)$ with
\begin{equation}
h(t_c(\epsilon),\epsilon)=0,\qquad t_c(0)=t_0.
\end{equation}
If $w(\epsilon)=b(t_c(\epsilon),\epsilon)$ is not identically zero, its leading term is
\begin{equation}
w(\epsilon)=\kappa_r\epsilon^r+O(\epsilon^{r+1}),\qquad
\kappa_r=\frac1{r!}\left.\frac{d^r}{d\epsilon^r}b(t_c(\epsilon),\epsilon)\right|_0\ne0.
\end{equation}
Equation~\eqref{eq:sm_b} gives $r\ge n$. If $w$ is identically zero, the crossing remains exact at $t_c$.

For $F=g^2$, $\partial_tF(t_0,0)=0$ and $\partial_t^2F(t_0,0)=2v^2>0$. In a smaller neighborhood $F$ is strictly convex in $t$ and has a unique local minimum $t_{\min}(\epsilon)$. On $t_c$,
\begin{equation}
\partial_tF(t_c,\epsilon)=8\operatorname{Re}[w^*\partial_tb(t_c,\epsilon)]
=O(|\epsilon|^{r+n}).
\end{equation}
The positive lower bound on $\partial_t^2F$ gives
\begin{align}
t_{\min}-t_c&=O(|\epsilon|^{r+n}),\\
h(t_{\min},\epsilon)&=O(|\epsilon|^{r+n}),\\
b(t_{\min},\epsilon)&=w(\epsilon)+O(|\epsilon|^{r+2n}).
\end{align}
Substitution proves Eq.~\eqref{eq:sm_law}. For finite $n$, $g_{\min}\le g(t_c,\epsilon)=2|w(\epsilon)|=O(|\epsilon|^n)$. At first order,
\begin{equation}
g_{\min}=2|\epsilon|
|\bra{u_{\bm q}(t_0)}\rho_A^{(1)}(t_0)\ket{u_{\bm q'}(t_0)}|
+O(\epsilon^2).
\label{eq:sm_linear}
\end{equation}

A fixed-time gap can include diagonal drift. For $b=\epsilon b_1+\epsilon^2b_2+\cdots$ and $h=h_0+\epsilon h_1+\cdots$,
\begin{equation}
t_c'(0)=-h_1(t_0)/v,\qquad
w=\epsilon b_1(t_0)+\epsilon^2[b_2(t_0)+t_c'(0)\partial_tb_1(t_0)]+O(\epsilon^3).
\label{eq:sm_moving_coefficient}
\end{equation}
The term proportional to $t_c'(0)$ accounts for the shift of the zero-detuning time.

\subsection{Residual symmetry}
When $D=\varnothing$, $V$ is charge neutral and $H(\epsilon)$ conserves the full charge. For scalar integer charge and nonempty $D$, let $m=\gcd D$. The residual symmetry is
\begin{equation}
S=e^{2\pi iQ/m}=S_A\otimes S_B,\qquad [H(\epsilon),S]=0.
\end{equation}
A pure preparation in a single residual sector has an $S$-invariant density operator. Evolution preserves this invariance and gives $[\rho_A,S_A]=0$. If $\Delta\notin m\mathbb Z$, the two branches remain in separate $S_A$ blocks. Transversality ensures that their crossing persists for sufficiently small $\epsilon$.

For vector charges let $\Lambda=\operatorname{span}_{\mathbb Z}D$. If $\bm\Delta\notin\Lambda$, characters of $\mathbb Z^d/\Lambda$ provide $\bm\theta$ such that
\begin{equation}
\bm\theta\cdot\bm\delta\in2\pi\mathbb Z\quad(\bm\delta\in D),\qquad
\bm\theta\cdot\bm\Delta\notin2\pi\mathbb Z.
\end{equation}
Smith normal form supplies this separation. The product symmetry $S=e^{i\bm\theta\cdot\bm Q}$ protects the crossing. Discrete factors or continuous conserved combinations can remain.

\subsection{Allowed and actual orders can differ}
Take $S^\alpha=\sigma^\alpha/2$, $A$ the first spin, and
\begin{equation}
H_{\rm s}=\bm S_1\cdot\bm S_2,\qquad Q=S_1^z+S_2^z,\qquad
\ket{\psi_0}=\ket{\uparrow\downarrow}.
\end{equation}
The eigenvalues $\cos^2(t/2),\sin^2(t/2)$ cross at $t_0=\pi/2$, $\lambda_*=1/2$. The following perturbations all have $D=\{\pm1\}$ and $n=1$. A field $S_1^x$ gives a nonzero linear gap. A field $S_1^x+S_2^x$ commutes with $H_{\rm s}$ and generates product rotations; the ES remains unchanged.

For actual $r=2$, choose
\begin{equation}
V=S_1^x+S_2^x+\alpha(S_1^z-S_2^z),\qquad \alpha\in\mathbb R\setminus\{0\}.
\end{equation}
The invariant subspace containing the initial state has basis
\begin{equation}
\ket p=\frac{\ket{\uparrow\uparrow}+\ket{\downarrow\downarrow}}{\sqrt2},\quad
\ket z=\frac{\ket{\uparrow\downarrow}+\ket{\downarrow\uparrow}}{\sqrt2},\quad
\ket s=\frac{\ket{\uparrow\downarrow}-\ket{\downarrow\uparrow}}{\sqrt2}.
\end{equation}
On this subspace,
\begin{equation}
H-\tfrac14\mathbb1=
\begin{pmatrix}0&\epsilon&0\\\epsilon&0&\alpha\epsilon\\0&\alpha\epsilon&-1\end{pmatrix},
\qquad \ket{\psi_0}=(\ket z+\ket s)/\sqrt2.
\end{equation}
Writing the state as $A\ket p+B\ket z+C\ket s$ gives
\begin{align}
A&=-it\epsilon/\sqrt2+\alpha(e^{it}-1-it)\epsilon^2/\sqrt2+O(\epsilon^3),\\
B&=1/\sqrt2+\alpha(1-e^{it})\epsilon/\sqrt2+O(\epsilon^2),\\
C&=e^{it}/\sqrt2+\alpha(1-e^{it})\epsilon/\sqrt2+O(\epsilon^2).
\end{align}
The reduced Bloch components are $r_x=2\operatorname{Re}(AB^*)$, $r_y=-2\operatorname{Im}(CA^*)$, $r_z=2\operatorname{Re}(BC^*)$. At $t_0$, they obey $r_x=+\alpha(t_0-1)\epsilon^2+O(\epsilon^3)$ and $r_y=-\alpha(t_0-1)\epsilon^2+O(\epsilon^3)$; $r_z$ has no linear term. A displacement $O(\epsilon^2)$ cancels $r_z$ without changing those leading components, giving
\begin{equation}
g_{\min}=\sqrt2|\alpha|(\pi/2-1)|\epsilon|^2+o(|\epsilon|^2).
\end{equation}

\section{Local breaking and preparation}
Assume $[H_A,Q_A]=[H_B,Q_B]=[H_{AB},Q_A+Q_B]=0$. Choose joint eigenstates $\ket m$ of $H_A$ and $Q_A$ with energies $E_m$, and assume $E_m\ne E_n$ whenever $m\ne n$ and $\bra mV_A\ket n\ne0$. For these pairs the local rotation has anti-Hermitian generator $K_A$ with
\begin{equation}
\bra mK_A\ket n=\frac{\bra mV_A\ket n}{E_n-E_m},\qquad
Y_A=1+\epsilon K_A+O(\epsilon^2).
\end{equation}
Choose the remaining matrix elements of $K_A$ to vanish. Then $Y_A^\dagger(H_A+\epsilon V_A)Y_A$ is diagonal through first order, and
\begin{equation}
Y_A^\dagger H_{AB}Y_A=H_{AB}+\epsilon[H_{AB},K_A]+O(\epsilon^2).
\end{equation}
For a characteristic nonresonant spacing $\delta E_A$ between levels connected by charge-changing components of $V_A$, the commutator gives the energy scale in Eq.~\eqref{eq:local} when $|\epsilon|\|V_A\|/\delta E_A\ll1$. For a dressed preparation, first-order mixing of branches separated by $\Delta$ requires a commutator component with transfer $\pm\Delta$.

The dressed preparation $Y_A(\epsilon)\ket{\phi_A}\otimes\ket{\phi_B}$ maps back to the charge-compatible reference product $\ket{\phi_A}\otimes\ket{\phi_B}$. A fixed bare preparation maps to $Y_A^\dagger(\epsilon)\ket{\phi_A}\otimes\ket{\phi_B}$. Its first-order correction on $A$, $-\epsilon K_A\ket{\phi_A}$, can populate other charge sectors with amplitudes of order $|\epsilon|\|V_A\|/\delta E_A$. For an analytic $\epsilon$-dependent preparation, the charge shifts of its order-$a$ Taylor coefficient enter the selection rule at order $a$, together with the shifts supplied by the Dyson insertions.

For the local symmetry-breaking terms in Fig.~\ref{fig:xxz}(c), $V_A$ and $V_B$ act within their respective halves. The product rotation $Y_A\otimes Y_B$ gives the first-order correction $\epsilon[H_{AB},K_A\otimes I_B+I_A\otimes K_B]$, and the product of the two dressed half-chain eigenstates maps back to its reference product in this frame. A uniform longitudinal field shifts each local level by $h_0q$, where $q$ is the half-chain magnetization. At large $h_0$, transitions changing $q$ by one unit have larger energy denominators, consistent with the reduced effective breaking in the field scan.

\section{Crossing extraction and XXZ implementation}
We use $S_j^\alpha=\sigma_j^\alpha/2$ with open boundaries and an equal bipartition. For each of the four disorder realizations (seeds 1--4), we prepare two reference products of half-chain eigenstates. For each half, the factor at fraction $f\in\{0.5,0.25\}$ is chosen by the zero-based energy rank $\lfloor f(N-1)\rfloor$ within the specified local charge sector of dimension $N$. The bare half-chain magnetizations are $(+1/2,-1/2)$ at $L=10,14$ and $(0,0)$ at $L=12$. The rotations in Fig.~\ref{fig:xxz}(b) are $R_j=e^{-i\theta_j S_j^y}$ with independent $\theta_j$ sampled uniformly from $[0.2,0.6]$ and shared between preparations of a given disorder realization.

We sample $0\le t\le40/J$ at steps of $0.01/J$ and select local minima of neighboring ordered eigenvalue differences with coarse gap below $0.05$ and lower eigenvalue at least $10^{-3}$. Each minimum is refined on successively finer time grids. Let $u_j^-$ and $u_j^+$ denote the rank-$j$ eigenvectors three grid steps before and after the coarse minimum, with endpoints clipped to the observation interval. We count an exchange of ranks $k,k+1$ when $|\langle u_k^-|u_{k+1}^+\rangle|^2>|\langle u_k^-|u_k^+\rangle|^2$. We classify an exchanging pair as a crossing if its refined gap falls below the threshold and as an avoided crossing otherwise. Approaches without exchange are near misses.

The rotation comparison and longitudinal-field scan classify six adjacent pairs among the seven leading eigenvalues using a gap threshold of $10^{-6}$. Each trajectory is classified separately, and the aggregate counts are normalized by 287 unperturbed events. Sector coherence is the Frobenius norm of the off-block part in the specified $S_A^z$ basis, averaged over time and then over the eight preparations. The field scan uses $h_j=h_0+r_j$, with the same disorder $r_j$ at $h_0=1.5,3,6$. The reference counts agree at all three fields because the uniform term $h_0Q$ vanishes in the reference sector. The single-site and intra-half breaking terms are
\begin{align}
V_{\rm site}&=\sum_jg_jS_j^x,\qquad g_j\sim\mathcal U[0.5,1.5],\\
V_{\rm in}&=\sum_{\substack{(j,j+1)\subset A\\\text{or }(j,j+1)\subset B}}
(S_j^xS_{j+1}^z+S_j^zS_{j+1}^x).
\end{align}
All three cases use $\epsilon=0.1$. For each local breaking term, the bare and dressed eigenbases of each isolated half are matched one to one by maximizing the sum of squared overlaps. The cut comparison uses $V_1$ below and the bare product preparation. At $h_0=6$, the classified counts for the single-site, intra-half, and cut breaking terms are 58, 55, and 4, respectively. Exchanges with refined gaps of at least $10^{-6}$ count as avoided crossings. At $h_0=1.5,3,6$ there are $13,196,229$ of them for the single-site terms, $9,81,229$ for the intra-half terms, and $32,101,208$ for the cut term. Their median gaps are $(3.0,1.1,0.31)\times10^{-4}$, $(2.1,1.9,0.61)\times10^{-4}$, and $(3.5,1.3,1.9)\times10^{-4}$, respectively. The events are not matched between fields.

\begin{figure}[htbp]
 \centering
 \includegraphics[width=0.86\linewidth]{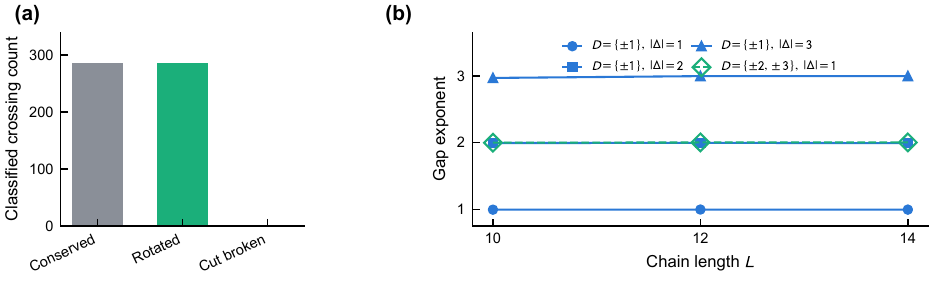}
 \caption{\label{fig:xxz_checks}XXZ crossing counts and gap exponents. (a) Raw counts for conserved, locally rotated, and cut-broken dynamics at $L=10$, using the same exchange criterion and $10^{-6}$ gap threshold as Fig.~\ref{fig:xxz}(b). (b) Median of the exponents fitted separately to each event at $L=10,12,14$. The two nearly overlapping quadratic series correspond to $V_1$ at $|\Delta|=2$ and $V_{23}$ at $|\Delta|=1$. The other two series show $V_1$ at $|\Delta|=1,3$. Both panels use four disorder realizations with two preparations each.}
\end{figure}

The gap-order scans use eight neighboring pairs among the nine leading eigenvalues and a reference-crossing threshold of $10^{-9}$. We identify the charges of the two branches by diagonalizing the $S_A^z$ blocks on each side of the refined reference crossing. We retain reference events with no other detected crossing closer than $0.2/J$ on the same trajectory. This temporal filter yields 249, 258, and 265 events at $L=10,12,14$. The theorem additionally requires spectral isolation and transversality. We tested both by diagonalizing the $S_A^z$ blocks at every reference crossing. With $\lambda_*$ the weight at the crossing, the distance from the doublet to the nearest other Schmidt weight has median $0.22\lambda_*$, $0.20\lambda_*$, and $0.19\lambda_*$ at $L=10,12,14$, with minima $1.3\times10^{-3}\lambda_*$, $4.3\times10^{-3}\lambda_*$, and $7.8\times10^{-4}\lambda_*$. The relative slope of the two branches has median $0.30$, $0.22$, and $0.19$ in units of $J\lambda_*$, with minima $0.028$, $0.010$, and $0.0091$. All events therefore satisfy both conditions. Keeping only events whose nearest other weight is at least $0.1\lambda_*$ away changes the median exponents in Fig.~\ref{fig:xxz_checks}(b) by less than $0.02$. For a cut between $c,c+1$, the breaking terms are
\begin{align}
V_1&=S_c^xS_{c+1}^z+S_c^zS_{c+1}^x,\\
V_2&=(S_c^+S_{c+1}^++\mathrm{h.c.})/2,\\
V_3&=(S_c^+S_{c+1}^+S_{c+2}^++\mathrm{h.c.})/2,\\
V_{23}&=V_2+V_3.
\end{align}
The scans use the bare reference products and strengths $\epsilon=0.01,0.02,0.05,0.1$. At each strength, we minimize the gap between the same two adjacent spectral ranks, starting at the reference time with a half-width of $0.1/J$ and then recentering and narrowing the search around each successive minimum. Each event-wise log--log fit uses at least two gaps strictly above $10^{-9}$.

Among the $V_2$, $|\Delta|=1$ parity controls, $1/179$, $3/190$, and $2/198$ events at $L=10,12,14$, respectively, exceed $10^{-9}$ at one strength. All six occur at $\epsilon=0.1$. We followed the signed difference of the two parity-block eigenvalues as $\epsilon$ increased. Five crossings move beyond the initial search window. The $L=10$ crossing shifts from $Jt_0=38.586$ to $Jt=38.423$, and two crossings each at $L=12$ and 14 also survive. For the remaining $L=12$ event, two zeros occur at $Jt=6.59513$ and $6.63815$ for $\epsilon=0.095$. They meet at $\epsilon\simeq0.09958$, $Jt\simeq6.61751$. At $\epsilon=0.1$ the two branches have a local minimum separation of $1.85\times10^{-7}$ while remaining in distinct parity blocks.

\begin{table}[htbp]
\caption{\label{tab:xxz}XXZ exponents at $L=10$, as medians of event-wise fits. A dash marks a pair of branches whose mixing is forbidden by conservation of $Q\bmod m$, with $m=\gcd D$.}
\begin{ruledtabular}\begin{tabular}{lccc}
Transfers & $|\Delta|=1$ & $|\Delta|=2$ & $|\Delta|=3$\\
$\{\pm1\}$ & 1.00 & 1.99 & 2.97\\
$\{\pm2\}$ & --- & 1.00 & ---\\
$\{\pm3\}$ & --- & --- & 1.00\\
$\{\pm2,\pm3\}$ & 2.00 & 1.00 & 1.00
\end{tabular}\end{ruledtabular}
\end{table}
For $|\Delta|=1,2,3$, the temporally isolated reference samples contain $(179,65,5)$ events at $L=10$, $(190,64,4)$ at $L=12$, and $(198,63,4)$ at $L=14$. Figure~\ref{fig:xxz}(d) takes the median of the minimum gaps at each strength. Figure~\ref{fig:xxz_checks}(b) instead takes the median of the fitted event-wise exponents. At $L=12,14$, the third-order median for unit transfers is 3.00.

\FloatBarrier
\section{Gauss-charge transfers and cooperative breaking}
The open pure-gauge ladder has $L_x=6$ plaquettes, 19 spin-1 links, and 14 vertices. Orient horizontal links to the right and vertical links upwards. Then
\begin{align}
G_v&=\sum_{\ell\in\mathrm{out}(v)} E_\ell-\sum_{\ell\in\mathrm{in}(v)} E_\ell,\\
U_p&=U_b U_{r_B}U_t^\dagger U_{r_A}^\dagger
\end{align}
for the leg and rung labels of plaquette $p$ as in Fig.~\ref{fig:gauge}(a). The cut plaquette has zero-based index $c=2$. Subsystem $A$ contains its two legs, its left rung, and the links farther left. Subsystem $B$ contains its right rung and the links farther right.

For each of the four disorder seeds (1--4), we sample $h_\ell$ and $g_\ell$ uniformly over the intervals in the Letter and draw 60 candidate electric-field configurations. Among those with a flippable cut plaquette, we choose the configuration with the largest connected component under plaquette flips. Starting from this configuration, we apply flips within each half to find its local connected component and prepare a product of eigenstates of the two internal half-ladder Hamiltonians in these components. On each side we choose zero-based energy rank $\lfloor f(N-1)\rfloor$, with $N$ the local component dimension and $f=0.5$ or $0.25$ shared between the two halves. Evolution uses the configuration basis closed under plaquette flips and the elementary gauge-breaking terms. Within each tested combination, the terms share a common breaking strength $\epsilon$.

Order the four cut-plaquette vertices left-upper, left-lower, right-upper, right-lower. Raising the electric field of one link gives
\begin{align}
d_t&=(1,0,-1,0),\qquad d_b=(0,1,0,-1),\\
d_A&=(-1,1,0,0),\qquad d_B=(0,0,-1,1).
\end{align}
The antiparallel term allows $\pm d_{\rm anti}$ with $d_{\rm anti}=d_t-d_b$, and the parallel term allows $\pm d_{\rm par}$ with $d_{\rm par}=d_t+d_b$. In Fig.~\ref{fig:gauge}(c), the basis states of $B$ are grouped by the joint values of $G^B_{\rm RU}$ and $G^B_{\rm RL}$. The plotted norm is
\begin{equation}
 C_B=\max_{t,s}\left(\sum_{q\ne q'}\|P_q\rho_B^{(s)}(t)P_{q'}\|_F^2\right)^{1/2},
\end{equation}
where $P_q$ projects onto the joint charge label $q$, $s$ indexes the eight preparations, and the time grid has 150 equally spaced points on $[0,40/J]$.

A signed combination of $d_t,d_b,d_A$ equaling $kd_B$ has unique coefficients $(k,-k,k)$, so its shortest length is $3|k|$. For $\{d_{\rm anti},d_A\}$ the coefficients are $(k,k)$, giving $2|k|$. For $d_B$ alone the length is $|k|$.

We find reference crossings among the leading nine eigenvalues on $0\le t\le40/J$ with grid spacing $0.01/J$. Candidate minima have a coarse gap below $0.05$ and a lower eigenvalue at least $10^{-3}$. We apply the same eigenvector-overlap test as in the XXZ chain and retain crossings with refined gap below $10^{-9}$. To assign the two branch charges, we diagonalize $\rho_B$ in its joint cut-charge blocks at $J(t-t_0)=\pm10^{-7}$ about each refined crossing time $t_0$. These blocks also test the two conditions of the theorem at all 2480 reference crossings. The distance from the doublet to the nearest other Schmidt weight has median $0.58\lambda_*$ and minimum $2.6\times10^{-3}\lambda_*$. The relative slope of the two branches has median $6.0$ and minimum $0.054$ in units of $J\lambda_*$. All crossings are therefore isolated and transverse.

For the perturbed evolution, at each trial time we select the two eigenvectors with the largest weights in the reference crossing's two-dimensional eigenspace. Starting with half-width $0.1/J$ around the reference time, we refine the minimum gap in seven rounds of 81 trial times, centering each new grid on the preceding minimum with a half-width of four preceding grid steps. Figure~\ref{fig:gauge}(b) takes the median of these gaps at each of $\epsilon=0.01,0.02,0.05,0.1$. Its gray band marks $g<10^{-9}$, which includes the six-step median at $\epsilon=0.01$.

Table~\ref{tab:gauge} gives medians of per-event log--log fits over the first three strengths. Each fit uses at least two gaps above $10^{-10}$ and requires the largest gap among the three strengths to be at least $10^{-7}$. In the sixth-order group, 383 events contribute three points and 18 contribute two. The other 49 all fall below the $10^{-7}$ maximum-gap threshold. Only two of the four disorder realizations contain double-dipole reference events. Their sixth-order fit medians are 6.02 (173 of 191 events, seed 2) and 5.82 (228 of 259, seed 3). The pooled median over the 401 accepted events is 5.86. Keeping only events whose nearest other weight is at least $0.1\lambda_*$ away changes the median exponents in Table~\ref{tab:gauge} by less than $0.02$.

\begin{table}[htbp]
\caption{\label{tab:gauge}Gauge-ladder opening orders and median fitted exponents. Within each numerical pair, the entries correspond to $\Delta=\pm d_B$ and $\pm2d_B$, respectively, with 2030 and 450 reference crossings before fit selection.}
\begin{ruledtabular}\begin{tabular}{lcc}
Gauge-breaking terms & Allowed orders & Median fitted exponents\\
$r_B$ & $1,\ 2$ & $0.96,\ 1.89$\\
anti+$r_A$ & $2,\ 4$ & $1.96,\ 3.96$\\
$t+b+r_A$ & $3,\ 6$ & $2.97,\ 5.86$
\end{tabular}\end{ruledtabular}
\end{table}

\begin{table}[htbp]
\caption{\label{tab:residual}Residual Gauss charges for the protected cases. Each set of gauge-breaking terms conserves the listed $R$. Its subsystem component $R_B$ distinguishes the two branches of $\rho_B$ separated by $d_B$.}
\begin{ruledtabular}\begin{tabular}{lc}
Gauge-breaking terms & Residual $R$\\
$t$, $t+b$, or anti & $G_{\rm LU}+G_{\rm RU}$\\
$r_A$ & $G_{\rm RU}$\\
parallel & $G_{\rm RU}-G_{\rm RL}$
\end{tabular}\end{ruledtabular}
\end{table}
The Gauss charges at the interior vertices of $B$ stay fixed under the tested gauge-breaking terms. Since the partial fluxes of $B$ sum to zero over all vertices, the accessible cut-charge labels have fixed $G_{\rm RU}^B+G_{\rm RL}^B$. The $B$ components of the conserved combinations in Table~\ref{tab:residual} distinguish the labels along this line, keeping their blocks decoupled as seen in Fig.~\ref{fig:gauge}(c).

\textit{Fixed-time and moving gaps on one plaquette.---}Consider one spin-1 plaquette initialized at zero flux on all four links. In the order $(t,b,r_A,r_B)$ the linear and quadratic field coefficients are $\bm h/J=(0.1,-0.3,0.4,-0.2)$ and $\bm g/J=(0.1,0.3,0.2,0.4)$, with the plaquette flip defined above. On the right rung $r_B$, the weights of the $E=+1$ and $-1$ branches cross at $Jt_0=1.638785$ with weight $0.051135$ each, well separated from the third weight $0.897731$. We apply $r_B$, anti+$r_A$, and $t+b+r_A$ in turn. Log--log fits at $\epsilon=0.010,0.015,0.020,0.030,0.040,0.050$ give slopes of $1.999,1.998,1.998$ for the gap at $t_0$. Minimizing the same doublet gap near $t_0$ at each strength gives $1.996,3.991,5.995$, respectively. The fixed-time detuning masks the higher-order openings on the last two routes.

\section{Molecular Hamiltonians, preparation, and convergence}
\subsection{Two-mode Fermi model}
With $Q_i=(a_i+a_i^\dagger)/\sqrt{2}$, the two-mode Hamiltonian is $H=H_0+k' Q_1Q_2^2+g\sum_iQ_i^4$, where $H_0=\sum_i\omega_i n_i$, $(\omega_1,\omega_2)=(2,1)$, $k'=2\sqrt{2}\times0.05$, and $g=0.005$. Let $V_{c0},V_{c1}$ denote the parts of the cubic potential that conserve and change $P=2n_1+n_2$, respectively, and define $V_{q0},V_{q1}$ similarly for the quartic potential. Normal ordering $k'Q_1Q_2^2$ yields a contraction $L=k'Q_1/2$ that acts only on mode 1. Grouping the breaking monomials by mode support gives $V_{\rm loc}=V_{q1}+L$ and $V_{\rm int}=V_{c1}-L$. We evolve with
\begin{equation}
H=H_P+\epsilon_{\rm loc}V_{\rm loc}+\epsilon_{\rm int}V_{\rm int},\qquad H_P=H_0+V_{c0}+V_{q0}.
\end{equation}
Each scan varies one coefficient with the other set to zero. Both use the same bare preparation $\ket{3,0}$ and the same polyad-conserving reference $H_P$, including its resonant intermode coupling. The intermode terms transfer $\delta P=\pm2,\pm4$, and the single-mode terms also allow $\pm8$. On the mode-1 cut, $P_A=2n_1$. Six reference crossings have $|\Delta P_A|=2$, six have $|\Delta P_A|=4$, and three have $|\Delta P_A|=6$. For either perturbation the first two groups allow a single transfer, while the last requires two.

We use $N_1=22$, $N_2=44$ oscillator states and sample 6001 times on $[0,150]$. For each perturbation we scan $\epsilon=0.01,0.03,0.10,0.30,1.00$. We refine local minima of the gap between the two largest Schmidt weights whenever their sampled gap is below $0.05$. We compare the leading Schmidt vector three time steps before the coarse minimum with the first two vectors three steps after it. If its squared overlap is larger with the second vector, we count an exchange. The plotted median includes exchanges with refined gap at least $10^{-7}$. In order of increasing strength, the intermode series contains $15,15,7,4,0$ such events and the single-mode series contains $14,15,15,11,8$. At $\epsilon_{\rm int}=1$ all ten candidates fail the exchange test, so the median is undefined.

In a separate weak-breaking calculation at matched variance we set $\epsilon_{\rm int}=0.011170$ or $\epsilon_{\rm loc}=0.026047$. Both yield $\max_t\operatorname{Var}P\simeq7.496\times10^{-5}$. Each of the 15 reference crossings has one resolved avoided crossing within $\pm0.2$ in time for each perturbation. Their median gaps are $7.888\times10^{-4}$ and $2.571\times10^{-4}$, respectively, giving a ratio of 3.068.

\begin{figure}[htbp]
 \centering
 \includegraphics[width=0.55\linewidth]{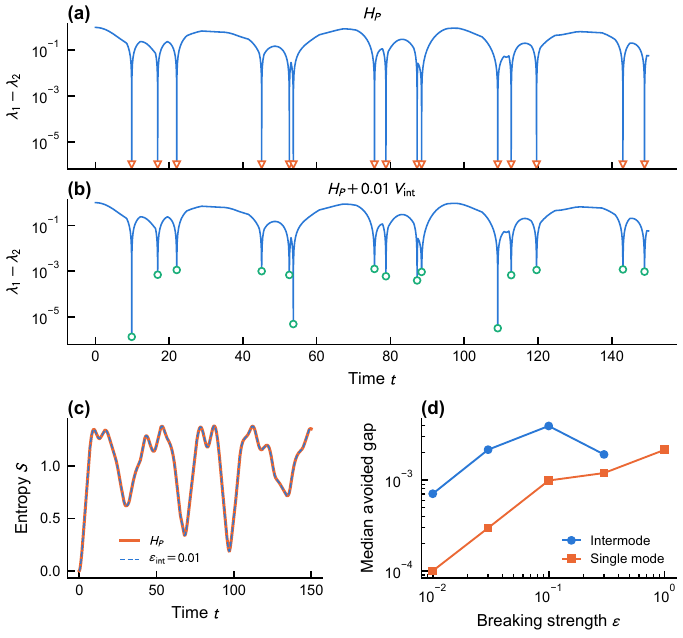}
 \caption{\label{fig:fermi_supp}Two-mode Fermi model from bare $\ket{3,0}$. (a,b) Gap between the two largest Schmidt weights versus time (semilogarithmic), under $H_P$ and under intermode breaking at $\epsilon_{\rm int}=0.01$. Triangles mark the 15 exact reference crossings at the display floor $10^{-6}$. Circles mark the refined gaps at the 15 avoided crossings. (c) Entanglement entropy for the same evolutions (linear axes). (d) Median avoided-crossing gap versus the strength of each breaking operator (log--log). The gap values are those of Fig.~\ref{fig:molecules}(b). The intermode series ends at $0.30$ because no event qualifies at $1.00$.}
\end{figure}

\subsection{Sextic CCSD(T) force fields}
Each triatomic has three dimensionless rectilinear normal coordinates. Electronic energies are sampled at $q_i=-1.5,-1.0,\ldots,1.5$; $q_3\mapsto-q_3$ symmetry reduces the $7^3$ points to 196 independent calculations. Frozen-core CCSD(T) uses cc-pVTZ for H/O and cc-pV(T+d)Z for S, with PySCF~\cite{PySCF2020}. We fit a polynomial of total degree six by least squares. The vibrational Hamiltonian combines independently calculated harmonic frequencies with the cubic through sextic coefficients of the fit,
\begin{equation}
H=\sum_i\omega_i(n_i+\tfrac12)+\sum_{3\le|\alpha|\le6}c_\alpha q^\alpha,
\qquad q_i=(a_i+a_i^\dagger)/\sqrt2.
\end{equation}
The rectilinear kinetic energy is included through the harmonic term. We use the normal-coordinate vibrational approximation, omitting the Coriolis and $\pi^2$ terms of the Watson Hamiltonian~\cite{Watson1968}.

Normal ordering moves creation operators to the left using $[a_i,a_j^\dagger]=\delta_{ij}$; contractions generate lower-degree terms. A monomial $\prod_i(a_i^\dagger)^{r_i}a_i^{s_i}$ has
\begin{equation}
\delta P=\sum_iw_i(r_i-s_i),\qquad (w_1,w_2,w_3)=(2,1,2).
\end{equation}
Zero-transfer monomials define $H_P$. Breaking terms on one mode define $V_{\rm loc}$, and those on multiple modes define $V_{\rm int}$. We use the same two operators for all three cuts.

For each mode we diagonalize its single-mode Hamiltonian, including all normal-ordered terms supported on that mode. We order the eigenvectors by the occupation number of their largest Fock component. Zero-point contractions contribute a linear term of about $-608$ cm$^{-1}$ on the H$_2$O symmetric stretch. The harmonic-energy cutoff is 40000 cm$^{-1}$ for H$_2$O (588 states) and 15000 cm$^{-1}$ for SO$_2$ (891 states). We project each dressed product onto the truncated basis and normalize it. Before the partial trace we embed the evolved state in the product occupation basis.

\subsection{High-order gaps and residual protection}
For H$_2$O we search all three cuts for reference crossings from the six bare states $\ket{200},\ket{120},\ket{040},\ket{020},\ket{100},\ket{002}$. Among the five largest Schmidt weights, we refine adjacent-pair gap minima with sampled gap below $0.05$ and lower weight at least $10^{-3}$. We retain pairs that exchange eigenvectors across the minimum and have a refined gap below $10^{-9}$. This gives 554 reference crossings from $\ket{200},\ket{120},\ket{002}$.

For unit polyad transfers we follow each minimum through nine approximately logarithmically spaced strengths from 0.01 to 0.16. At each strength we center the time window on the preceding minimum and shift it if the minimum reaches an edge. We use eleven refinements with 81 points per level. The numerical floor is $1.53\times10^{-13}$, the larger of the 99th percentiles of the reference gaps and the $3\mathbb Z$ control gaps. Fitting gaps above ten times this floor leaves five to nine strengths per event. For $|\Delta P_A|=4$, the median exponents are 4.00, 3.98, and 4.02 for $\nu_1,\nu_2,\nu_3$, from 217, 139, and 100 crossings. For $|\Delta P_A|=2$, the medians are 1.99 and 2.01 for $\nu_1,\nu_2$, with no events on $\nu_3$.

For transfers in $3\mathbb Z$, conservation of $P\bmod3$ keeps the two branches of each reference crossing in distinct $P_A\bmod3$ sectors. Across the three cuts at $\epsilon=0.04,0.11,0.16$, 553 of 554 events yield refined gaps below $2.6\times10^{-13}$ at all three strengths. For the $\nu_1$ control in Fig.~\ref{fig:molecules}(a), we refine the same 266 reference events at all nine strengths of the unit-transfer scan.

\begin{figure}[htbp]
 \centering
 \includegraphics[width=3.5in]{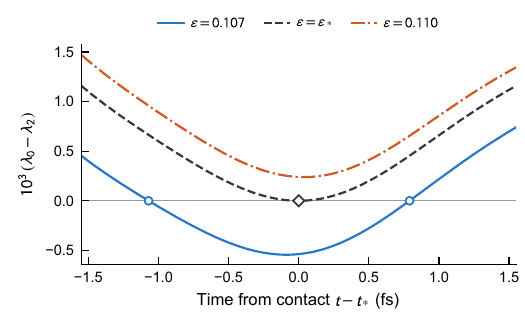}
 \caption{\label{fig:h2o_contact}Coalescence of two crossing times in the H$_2$O $\nu_1$ cut for bare $\ket{200}$ and transfers in $3\mathbb Z$. Here $\lambda_q$ is the largest weight in the block $2n_1\bmod3=q$. Both axes are linear. Time is measured from the contact at $t_*=2.664633$ ps. Open circles mark two crossings at $\epsilon=0.107$, and the diamond marks their tangency at $\epsilon_*$. The minimum lies above zero at $\epsilon=0.110$.}
\end{figure}

The remaining event occurs for bare $\ket{200}$ on the $\nu_1$ cut, at $t_0=2.65753$ ps in the reference evolution. To follow it, we compare the largest eigenvalues in the two blocks labeled by $2n_1\bmod3=0,2$. Their signed difference has two nearby zeros that approach each other as $\epsilon$ increases (Fig.~\ref{fig:h2o_contact}). At $\epsilon_*\simeq0.10910$ the zeros coalesce and the relative slope vanishes. At $\epsilon=0.110$ the difference has a positive local minimum of $2.386\times10^{-4}$. Residual symmetry keeps the two blocks decoupled throughout. The transverse crossing persists locally at weak breaking and terminates at the finite-strength tangency.

\FloatBarrier
\subsection{Local/intermode comparison and preparation baseline}
\begin{table}[htbp]
\caption{\label{tab:molecular}Full-strength gaps and coherences for dressed preparations. Paired entries give single-mode and intermode breaking, respectively. The baseline uses the same preparation under $H_P$ alone. For each Hamiltonian the median includes resolved avoided crossings between ranks 1--2 or 2--3, pooled across the three cuts. These events have sampled gaps below $0.05$, eigenvector exchange, and refined gaps of at least $10^{-6}$. A dash denotes an empty sample. The coherence $C$ is the Frobenius norm of the off-block elements in the indicated basis, averaged over time and then over cuts.}
\begin{ruledtabular}\begin{tabular}{llcccc}
Molecule & State & Baseline gap & ES gap & Bare-Fock $C$ & Dressed $C$\\
H$_2$O & $\ket{100}$ & $3.1\times10^{-4}$ & $4.4\times10^{-4}/1.2\times10^{-3}$ & $.17/.21$ & $.008/.24$\\
 & $\ket{020}$ & $5.3\times10^{-4}$ & $1.6\times10^{-4}/3.5\times10^{-3}$ & $.12/.17$ & $.011/.21$\\
 & $\ket{200}$ & $1.7\times10^{-2}$ & $2.1\times10^{-3}/1.7\times10^{-2}$ & $.23/.28$ & $.016/.29$\\
 & $\ket{002}$ & $2.9\times10^{-2}$ & $6.9\times10^{-4}/5.8\times10^{-3}$ & $.10/.26$ & $.014/.27$\\
SO$_2$ & $\ket{100}$ & $4.6\times10^{-5}$ & ---$/1.5\times10^{-4}$ & $.10/.11$ & $.0006/.13$\\
 & $\ket{020}$ & $1.6\times10^{-4}$ & ---$/5.8\times10^{-4}$ & $.09/.10$ & $.001/.12$\\
 & $\ket{200}$ & $3.3\times10^{-4}$ & $3.9\times10^{-5}/8.3\times10^{-4}$ & $.16/.19$ & $.001/.22$\\
 & $\ket{002}$ & $1.4\times10^{-6}$ & ---$/9.1\times10^{-3}$ & $.06/.13$ & $.002/.11$
\end{tabular}\end{ruledtabular}
\end{table}
The dressed products occupy several total-polyad sectors and can therefore yield finite gaps under $H_P$ alone. Their squared overlaps with the corresponding bare Fock states span $0.63$--$0.97$ in H$_2$O and $0.89$--$0.99$ in SO$_2$. In the preparation order of Table~\ref{tab:molecular}, the corresponding polyad variances are $0.70,0.16,2.22,0.18$ for H$_2$O and $0.17,0.045,0.50,0.037$ for SO$_2$. For H$_2$O the intermode median exceeds the baseline for $\ket{100}$ and $\ket{020}$, is comparable to it for $\ket{200}$, and lies below it for $\ket{002}$ (Table~\ref{tab:molecular}). For SO$_2$ the intermode median exceeds the baseline for all four preparations. Single-mode breaking gives much smaller dressed-basis coherence and yields resolved avoided crossings only for $\ket{200}$ in SO$_2$.

For the six bare states $\ket{100},\ket{020},\ket{200},\ket{002},\ket{040},\ket{120}$ of each molecule, the same event criteria give a larger median gap under single-mode breaking for $\ket{100}$, $\ket{120}$, and $\ket{200}$ in H$_2$O and for $\ket{040}$ in SO$_2$. For H$_2$O $\ket{200}$ the single-mode and intermode medians are $1.9\times10^{-2}$ and $4.5\times10^{-3}$. These four orderings persist at cutoffs of 56000 cm$^{-1}$ for H$_2$O and 20000 cm$^{-1}$ for SO$_2$. For H$_2$O $\ket{020}$ the two medians are comparable and their order changes with the cutoff.

\subsection{Cutoff and force-field limits}
H$_2$O was checked at cutoffs 40000, 48000, 56000, and 64000 cm$^{-1}$, with dimensions 588, 963, 1451, and 2052. The sextic potential is a local fit in normal coordinates. At higher cutoffs we restrict $v_2\le26$ to exclude unphysical bending states from its large-displacement instability. Among nine assigned low-lying levels, the largest shift between the lowest and highest cutoffs is about 0.4 cm$^{-1}$. Fourth-order exponents and residual protection persist at 56000 cm$^{-1}$. The H$_2$O median gaps in Table~\ref{tab:molecular} change by less than 10\% from 40000 to 56000 cm$^{-1}$. The SO$_2$ medians change by less than 2\% from 15000 to 20000 cm$^{-1}$.

\section{Reduced-state diagnostics, noise, and measurement}
\subsection{Testing charge blocks}
Sector populations and selected off-block coherences can be measured in the eigenbasis of a candidate local charge. A resolved coherence between two sectors reveals mixing between them. For a single-mode cut with definite total polyad, each local polyad sector contains one Fock state. Photon counting locates a transverse reference crossing when the population difference of the two corresponding Fock states changes sign.

Reduced states sampled at times $t_j$ also test for common blocks on the occupied support. Their common commutant is the kernel of $\sum_j M_j^\dagger M_j$, where $M_jX=[X,\rho_A(t_j)]$~\cite{KoashiImoto2002,MoudgalyaMotrunich2023}. Its dimension counts blocks when the sampled matrices act irreducibly within each block and distinct blocks have no intertwiners.

For the unperturbed $L=14$ XXZ chain (seed 3, $f=0.25$), all 128 eigenvalues of the time-averaged reduced state exceed the $10^{-10}$ support cutoff. To count common blocks, we diagonalize a random real linear combination of the sampled states and form a graph in its eigenbasis, with edge weights $\langle|[\rho_A(t_j)]_{ab}|^2\rangle_j$ for $a\ne b$. For a linear combination with simple spectrum, the connected components identify the common blocks. The graph Laplacian has eight eigenvalues near zero, consistent with the eight subsystem magnetizations. The numerical counting threshold, $10^{-8}$ times the tenth eigenvalue, is $1.51\times10^{-19}$. Seven eigenvalues fall below this threshold. The eighth is $3.08\times10^{-19}$ and the ninth is $3.07\times10^{-12}$.

\subsection{Noise and residual symmetry}
If the initial density operator is invariant under a residual product symmetry, covariant Lindblad evolution keeps the reduced state block diagonal~\cite{AlbertJiang2014}. In the two-mode benchmark, independent loss and heating transfer population through jumps of definite polyad charge, and number dephasing damps Fock-state coherences. All three channels preserve the reduced charge blocks. At sufficiently weak noise, a transverse crossing between blocks persists at a nearby time. The collective jump $(a_1+a_2)/\sqrt2$ combines different transfers for $P=2n_1+n_2$ and can generate off-block coherence. For mixed dynamics we track the reduced-state eigenvalues.

\subsection{Measuring the moving gap}
For a single-mode cut, we simulate one-cavity tomography with photon counting at 25 displacement settings and physical state reconstruction~\cite{Smolin2012}. At one calibrated time, $N$ is the total number of shots across the settings. To construct a zero-gap control, we replace the two eigenvalues of the doublet by their mean in the same eigenbasis. We require the reconstructed gap to exceed the 95th percentile of the control distribution in at least 90\% of signal trials. Across the six events with finite shot estimates, the median $Ng^2$ is 88, giving the empirical estimate $N\simeq90/g^2$ for these events. The bare H$_2$O preparation $\ket{200}$ requires about $10^5$ simulated shots to resolve $g\simeq0.032$.

Tomography can also calibrate a targeted measurement of an isolated doublet. For two Fock states $\ket m,\ket n$, photon counting gives their population difference $p_m-p_n$. Selective $\pi/2$ rotations with phases differing by $\pi/2$ convert the two quadratures of $\rho_{mn}$ into population differences. Number-selective cavity control supplies the operations for such readout~\cite{Heeres2015}. The eigenvalue difference of the projected matrix, in terms of the original populations and coherence, is
\begin{equation}
g_{\rm proj}(t)=\sqrt{[p_m(t)-p_n(t)]^2+4|\rho_{mn}(t)|^2}.
\end{equation}
This equals the spectral gap when the two Fock states span the doublet. Couplings to other levels can contribute at the leading opening order, so tomography near the crossing provides a check on the projection. At each breaking strength, fits to the populations and coherence on both sides of the crossing give the moving minimum. Resolved minima test the opening order. For unresolved minima, the same protocol gives a detection limit at each calibrated time and an independent readout of off-block coherence.
\end{document}